%% file: template.tex
\documentclass{article}

\usepackage{arxiv}

\usepackage[utf8]{inputenc} 
\usepackage[T1]{fontenc}    
\usepackage{hyperref}       
\usepackage{url}            
\usepackage{booktabs}       
\usepackage{amsmath}
\usepackage{amsfonts}       
\usepackage{nicefrac}       
\usepackage{microtype}      
\usepackage{lipsum}
\usepackage{graphicx}
\usepackage{multirow}

\graphicspath{ {./images/} }

\title{Injecting Flashback-Style Spatio-Temporal Signals into Self-Attention for POI Recommendation}

\author{
 Yijie Zhang \\
  Independent Researcher\\
  \texttt{wingszhangyijie@gmail.com} \\
   \And
 Congcong Ma \\
  School of Artificial Intelligence\\
  Jiangxi Normal University\\
  \texttt{timedegree12@gmail.com} \\
}

\begin{document}
\maketitle
\input{chapter/abstract}

\input{chapter/1introduction}

\input{chapter/2related_work}

\input{chapter/3method}

\input{chapter/4experiment}

\input{chapter/5conclusion}

\bibliographystyle{unsrt}  
\bibliography{references}  

\end{document}

%% file: chapter/abstract.tex
\begin{abstract}
Sequential Point-of-Interest (POI) recommendation requires modeling not only sequential dependencies but also spatial and temporal signals. Attention-based sequential recommenders such as SASRec capture long-range dependencies in parallel, but standard self-attention ignores the time gaps, periodic patterns, and geographic distances that are essential in POI recommendation. Flashback-style spatio-temporal modulation has been shown to be effective in RNN-based models, but directly transferring it to self-attention is non-trivial because the inner-product score can be negative and causal masking is required. We propose STARec, whose core module, SpatioTemporal Attention (STAttention), modulates the standard attention score with a temporal term combining periodicity and temporal decay and a spatial term modeling distance decay. STAttention applies softmax normalization and an additive causal mask, preserving parallel computation while injecting spatio-temporal signals only at the score-computation step. Experiments on Gowalla and Foursquare show that the benefit of spatio-temporal modulation is conditional rather than universal. Attention-based models occupy the top two positions on both datasets. STARec achieves the best HR\(^+\)@10 and NDCG\(^+\)@10 on Gowalla, while SASRec remains stronger on Foursquare and STARec is second. We further use a distance-aware negative sampling protocol that selects the 1,000 locations closest to the user's last location, making evaluation more spatially realistic and challenging than random sampling. Our analysis suggests that lower training loss does not guarantee better test performance and that the temporal term can be redundant or slightly harmful on sparse data, whereas the spatial term is the main contributor. These results indicate that spatio-temporal signals should be injected selectively and validated under dataset-specific conditions.
\end{abstract}

\keywords{POI recommendation \and sequential recommendation \and attention mechanism \and spatio-temporal information}

%% file: chapter/1introduction.tex
\section{Introduction}

User mobility modeling is a fundamental problem for understanding human dynamics and for building smart-city applications. One key task is to predict a user's next location from historical mobility traces~\cite{noulas2012mining}. With the widespread use of Location-Based Social Networks (LBSNs), such traces are often available as sequences of check-ins, where each check-in records a user's presence at a Point of Interest (POI) at a specific time. This makes next-POI recommendation a sequential prediction problem with rich spatial and temporal contexts.

Traditional methods often rely on static user-mobility features, such as hand-crafted historical visit counts~\cite{noulas2012mining}. However, such features are generated from historical data without explicitly modeling the sequential patterns of user mobility, which are important clues for location prediction~\cite{liu2016predicting}. Recently, Recurrent Neural Networks (RNNs) have been used to model sequential mobility data~\cite{zhao2020go}. However, classical RNN architectures, such as vanilla RNN, Long Short-Term Memory (LSTM), and Gated Recurrent Unit (GRU), were originally designed for language modeling and are not well suited to sparse and incomplete mobility traces. On LBSNs, check-ins are shared voluntarily, so a user's mobility trace is often sparse; in the datasets used in our experiments, the average number of interactions per user is only on the order of tens to about one hundred. Such sparsity and incompleteness hinder the direct application of RNNs to location prediction~\cite{feng2018deepmove}.

To handle sparse mobility traces, existing works incorporate spatiotemporal factors into RNN architectures, since spatiotemporal contexts are strong predictors of user mobility~\cite{yang2014modeling}. The most common scheme is to feed the temporal and spatial distances between successive check-ins into the recurrent hidden-state transition. Given a mobility trace represented as a sequence of locations $\{\dots,\ell_{i-1}, \ell_i, \ell_{i+1},\dots\}$, a classical RNN computes a hidden state $h_i$ from the current location $\ell_i$ and the previous hidden state $h_{i-1}$, i.e., $h_i=F(\ell_i,h_{i-1})$. To add spatiotemporal factors, existing techniques compute the temporal and spatial distances between the previous and current check-ins, denoted by $\Delta T_{i-1,i}$ and $\Delta D_{i-1,i}$, and feed them as additional inputs, i.e., $h_i=F(\ell_i, h_{i-1},\Delta T_{i-1,i},\Delta D_{i-1,i})$. This scheme has been instantiated by using spatiotemporal-specific transition matrices parameterized by $\Delta T_{i-1,i}$ and $\Delta D_{i-1,i}$~\cite{liu2016predicting}, or by extending/adding gates controlled by these distances in LSTM~\cite{kong2018hst,zhao2020go}.

However, this scheme cannot fully benefit from the rich historical spatiotemporal contexts encoded in the mobility trace. From a temporal perspective, feeding only distances between successive check-ins to the RNN unit may ignore the temporal periodicity of user mobility. Human activities exhibit universal periodic patterns~\cite{gonzalez2008understanding}; for example, users often revisit POIs after daily periods. Historical check-ins whose temporal distance to the current time is close to such daily peaks can therefore be more predictive. Iteratively feeding adjacent temporal distances into an RNN often fails to capture this effect, because the relevant historical check-in may be several steps away. From a spatial perspective, feeding only successive spatial distances oversimplifies spatial regularity. Users' check-ins in frequently visited regions are often biased toward certain POIs~\cite{yang2014modeling}; the closer a past check-in is to the current location, the more helpful it may be for predicting the next location. Again, considering only adjacent spatial distances cannot capture such distances over multiple steps.

Flashback~\cite{yang2020flashback} addresses these limitations by using spatiotemporal context to search past hidden states with high predictive power, rather than only modifying the recurrent hidden-state transition. This design can exploit long-range temporal periodicity and spatial context, and it can be instantiated with different RNN units. However, Flashback is still an RNN-based architecture: its historical search is built on recurrent hidden states, and its spatiotemporal weighting is normalized directly from nonnegative terms. It does not exploit the parallel self-attention formulation that has become a strong alternative for sequential recommendation.

Attention-based sequential recommendation, such as SASRec~\cite{kang2018sasrec}, models user action sequences with self-attention inspired by~\cite{vaswani2017attn}. Its parallel formulation captures long-range dependencies more efficiently than RNNs. However, standard attention computes the score from the query-key inner product and ignores the spatial and temporal signals that are essential in POI recommendation. Directly transferring Flashback-style spatiotemporal modulation to self-attention is also non-trivial: the inner-product score can be negative, so the nonnegative normalization used in Flashback cannot be applied directly, and a causal mask is needed to preserve temporal order.

In this paper, we propose STARec, whose core module is SpatioTemporal Attention (STAttention). STAttention modulates the standard attention score with a temporal term and a spatial term:
\begin{equation}
a'_{(u,t_i,j)}
=
\frac{q_{(u,t_i)} k_j^\top}{\sqrt{d}}\,
h(\Delta t_{(u,t_i,j)})\,
g(\Delta s_{(u,t_i,j)}),
\end{equation}
where \(h(\Delta t)\) combines a periodic cosine factor with temporal decay, and \(g(\Delta s)\) models distance decay. Unlike Flashback, the modulated score can be negative because of the inner product; we therefore apply softmax normalization and an additive causal mask. This design injects spatiotemporal signals only at the score-computation step, leaving normalization and aggregation unchanged, and preserves the parallel computation of standard attention.

We evaluate STARec on two real-world LBSN datasets, Gowalla and Foursquare, against RNN-based methods, Flashback variants, and attention-based methods. The results show that the benefit of spatiotemporal modulation is conditional rather than universal. Attention-based models occupy the top two positions on both datasets. On Gowalla, STARec achieves the best HR\(^+\)@10 (0.4482) and NDCG\(^+\)@10 (0.3108), outperforming SASRec. On Foursquare, SASRec remains the strongest method, while STARec is second. Our analysis suggests that STARec can attain lower training loss than SASRec without consistently better test performance, indicating an overfitting risk. The parameter study, conducted as a one-factor-at-a-time isolation analysis, shows that the spatial term is the main contributor, whereas the temporal term alone can be redundant or slightly harmful on sparse Gowalla. The ablation study is consistent with this picture: removing the distance factor causes a larger drop than removing the time factor.

Our contributions are as follows.
\begin{itemize}
    \item We propose STAttention, which injects Flashback-style spatiotemporal modulation into self-attention for POI recommendation. It combines temporal periodicity/decay and spatial distance decay in the attention score, uses softmax normalization to handle possibly negative scores, and preserves causal parallel computation.
    \item We build STARec on STAttention and compare it with RNN-based, Flashback-based, and attention-based baselines on Gowalla and Foursquare. STARec achieves the best performance on Gowalla and remains competitive on Foursquare, while exposing dataset-dependent trade-offs.
    \item We adopt a distance-aware negative sampling protocol: instead of random negative sampling, the candidate set consists of the 1,000 locations closest to the user's last location. This setting better reflects the spatial locality of POI visits and makes evaluation more challenging, because nearby candidates are harder to distinguish.
    \item We provide a systematic analysis through training-process inspection, one-factor parameter isolation, and ablation. The results show that spatiotemporal signals should be injected selectively: hand-crafted signals may overlap with information already captured by the sequence model, and their benefit depends on data density and model capacity.
\end{itemize}

The remainder of this paper is organized as follows. Section~\ref{sec:method} presents the problem formulation and STAttention. Section~\ref{sec:experiment} describes the experimental setup and results. Section~\ref{sec:conclusion} concludes the paper and discusses future work.

%% file: chapter/2related_work.tex
\section{Related Work}

\paragraph{Sequential Recommendation.}



Sequential Recommendation models user preferences by exploiting historical interactions. Early methods factorize personalized Markov Chains, conditioning the next interaction on previous one through item-to-item transition probabilities \cite{rendle2010factorizing, figueiredo2016tribeflow}. With the development of deep learning, Recurrent Neural Networks (RNNs) replace the fixed order dependency with a hidden state that summarizes the history \cite{elman1990rnn}, and gated variants such as LSTM \cite{graves2012lstm} and GRU \cite{cho2014gru} make the state easier to train across long sequences. Since the recurrent cell can be replaced without changing the rest of the pipeline, RNN/LSTM/GRU variants form an axis of our comparison (~\autoref{ch:comparison methods}). GRU4Rec applies a gated network to session-based prediction \cite{hidasi2015session,hidasi2018GRU4Rec}; later work improves its training through data augmentation and input-distribution correction \cite{tan2016improved}, and adds attentions over the session to capture a user's primary interest \cite{li2017neural}.

Most recently, self-attention removes the recurrent state altogether and relates any two positions directly \cite{vaswani2017attn}. SASRec applies causally masked self-attention to next-item prediction \cite{kang2018sasrec}, and BERT4Rec replaces the casual mask with a Cloze objective over bidirectional context \cite{sun2019bert4rec}. Another parallel line leaves the architecture intact but change what is fed into it: TiSASRec encodes the relative time interval between two interactions as an additional embedding to the item representation \cite{li2020time}. This line of work shows that auxiliary signals can be injected without replacing the backbone; POI recommendation extends this setting by making absolute time and geography central.


\paragraph{POI Recommendation.}


POI recommendation is a specialization of sequential recommendation: instead of predicting the next item, it predicts the location a user is likely to visit next from historical check-in records. Beyond an item and its position in the sequence, each interaction carries a timestamp and geographic coordinates, which conventional item sequences usually lack. These attributes give rise to three regularities of human mobility that sequential recommenders do not explicitly model: \emph{geographical influence}~\cite{ye2011exploiting}, \emph{temporal decay}~\cite{yang2020flashback}, and \emph{periodicity}~\cite{feng2018deepmove}. Geographical influence ties a visit to its spatial proximity to previously visited locations; temporal decay ties it to recency; periodicity ties it to daily or weekly cycles. These regularities are particularly important because check-in traces are sparse and irregular, so a model must exploit spatial and temporal context rather than rely only on item transitions.

Existing methods inject these signals at different points in the pipeline. ST-RNN incorporates spatial and temporal distances into the transition matrix~\cite{liu2016predicting}; DeepMove retrieves relevant historical visits before prediction~\cite{feng2018deepmove}; GeoSAN learns geography-aware location representations~\cite{lian2020geography}; Flashback modulates recurrent gates or hidden states with spatio-temporal context~\cite{yang2020flashback}; and STAN injects spatial and temporal signals into attention layers~\cite{luo2021stan}. These designs demonstrate the value of spatio-temporal context, but they often entangle the signal with architectural modifications. Consequently, it remains unclear whether the observed gains come from the spatio-temporal signal itself or from the changed backbone, and how much each signal contributes independently. This motivates our controlled setting: we hold the sequential backbone fixed and vary only the spatio-temporal modulation, thereby isolating its effect. We further evaluate with a distance-aware negative sampling protocol that selects the 1,000 locations closest to the user's last location, which better reflects spatial locality and makes the comparison more challenging than random sampling. In this way, we ask whether explicit spatio-temporal signals improve POI recommendation once the backbone is fixed, and when such signals help or hurt.

%% file: chapter/3method.tex
\section{Method}
\label{sec:method}

In this section, we present SpatioTemporal Attention (STAttention), a method inspired by Flashback\cite{yang2020flashback} for capturing spatial and temporal information in POI recommendation. Before describing STAttention, we first formulate the POI recommendation problem, which differs from traditional sequential recommendation (e.g., SASRec\cite{kang2018sasrec}) in that each interaction involves a user, a location, a timestamp and a geographical distance. We then decompose the standard attention computation into three steps and identify where spatial and temporal signals can be incorporated. Finally, we model periodic patterns and temporal decay in time gaps, as well as distance decay in spatial gaps, and inject these signals into the attention weights to form STAttention.



\subsection{Problem Formulation}

We formulate POI recommendation as a sequential recommendation task that incorporates spatial and temporal information. Let $\mathcal{U}=\{u_1,\dots,u_N\}$ be the set of users and $\mathcal{L}=\{\ell_1,\dots,\ell_M\}$ be the set of locations, where each location $\ell_i\in\mathcal{L}$ has geographic coordinates $(x_i,y_i)$. For each user $u \in \mathcal{U}$, the historical check-in sequence is 
\begin{equation}
J_u = \big((\ell_{u,1},t_{u,1}),\dots,(\ell_{u,n_u},t_{u,n_u})\big),
\end{equation}
where $n_u$ is the sequence length, $\ell_{u,j} \in \mathcal{L}$ is the location visited as the $j$-th check-in, $t_{u,j}$ is the corresponding timestamp, and $t_{u, 1} \le \cdots \le t_{u, n_u}$.

Given $J_u$ and a candidate location $\ell \in \mathcal{L}$, the preference score is computed as
\begin{equation}
y_{u\ell}=f(u,\ell,J_u),
\end{equation}
where $f$ is the recommendation model. The task is to rank candidate locations by $y_{u\ell}$ and recommend the top-$k$ locations that user $u$ is most likely to visit next.

POI recommendation differs from traditional sequential recommendation in that each interaction contains a location and a timestamp, and each location has geographic coordinates. Consequently, $f$ should capture not only sequential patterns but also temporal effects (e.g., time gaps and periodicity) and spatial effects (e.g., distance decay). This difference motivates the spatio-temporal attention mechanism described in the following subsections.

\subsection{Spatio-Temporal Attention}

Standard attention captures sequential dependencies but ignores the spatial and temporal signals that are essential in POI recommendation. To extend attention to these signals, we first decompose the standard attention computation into three steps. Let $q_{(u,t_i)}\in\mathbb{R}^d$ be the query encoding the state of user $u$ at timestamp $t_i$, and let $k_j\in\mathbb{R}^d$ and $v_j\in\mathbb{R}^d$ be the key and value of the $j$-th location attended by the query. For a user $u$ check-in sequence of length $L$, standard attention computes
\begin{align} a_{(u,t_i,j)} &= \frac{q_{(u,t_i)} k_j^\top}{\sqrt{d}}, \label{eq:std-score}\\
\hat{a}_{(u,t_i,j)} &= \frac{\exp(a_{(u,t_i,j)})} {\sum_{m=1}^{L}\exp(a_{(u,t_i,m)})}, \label{eq:std-softmax}\\
o_{(u,t_i)} &= \sum_{j=1}^{L}\hat{a}_{(u,t_i,j)} v_j. \label{eq:std-output}
\end{align}
Here $d$ is the hidden dimension and $L$ is the number of locations attended by the query. The first step computes the similarity between the query and each key, the second step converts similarities into attention weights, and the third step aggregates the values.

The first step is the natural place to inject spatial and temporal signals: if the similarity between the query and a location also depends on their time gap and distance gap, these signals will affect the attention weights and thus the output. Flashback \cite{yang2020flashback} adopts such an attention-like formulation:
\begin{align}
a'_{(u,t_i,j)} &= h(\Delta t_{(u,t_i,j)})\, g(\Delta s_{(u,t_i,j)}), \quad h(\cdot),g(\cdot)\ge 0,\\
\hat{a}'_{(u,t_i,j)} &= \frac{a'_{(u,t_i,j)}}{\sum_{m=1}^{L}a'_{(u,t_i,m)}},\\
o'_{(u,t_i)} &= \sum_{j=1}^{L}\hat{a}'_{(u,t_i,j)} v_j,
\end{align}
where $\Delta t_{(u,t_i,j)}$ and $\Delta s_{(u,t_i,j)}$ are the time gap and distance gap between the query state and location $j$. Because $h$ and $g$ are nonnegative, Flashback can normalize the modulated scores directly.

Building on this idea, we define STAttention by modulating the standard inner-product score with the temporal and spatial terms:
\begin{equation}
a'_{(u,t_i,j)} = \frac{q_{(u,t_i)} k_j^\top}{\sqrt{d}}\, h(\Delta t_{(u,t_i,j)})\, g(\Delta s_{(u,t_i,j)}).
\label{eq:stattention-score}
\end{equation}
Unlike Flashback, the score in Eq.~\eqref{eq:stattention-score} can be negative because of the inner product; we therefore use a softmax normalization:
\begin{equation}
\hat{a}'_{(u,t_i,j)} = \frac{\exp(a'_{(u,t_i,j)})} {\sum_{m=1}^{L}\exp(a'_{(u,t_i,m)})}.
\label{eq:stattention-softmax}
\end{equation}
The output is then computed by Eq.~\eqref{eq:std-output} with $\hat{a}$ replaced by $\hat{a}'$.

Specifically, the temporal term $h$ models both periodic patterns and temporal decay, while the spatial term $g$ models distance decay:
\begin{align}
h(\Delta t) &= \frac{\cos(2\pi \Delta t/P)+1}{2} \exp(-\lambda_t \Delta t), \label{eq:temporal-term}\\
g(\Delta s) &= \exp(-\lambda_s \Delta s), \label{eq:spatial-term}
\end{align}
where $P$ is the period of the periodic pattern, $\lambda_t,\lambda_s\ge 0$ are decay rates, and $\Delta t,\Delta s\ge 0$ are the time and distance gaps. The cosine factor in Eq.~\eqref{eq:temporal-term} captures periodicity, while the exponential factors in Eqs.~\eqref{eq:temporal-term} and \eqref{eq:spatial-term} capture temporal and spatial decay, respectively. These terms ensure that nearby and temporally relevant locations receive larger attention weights. This formulation extends standard attention only at the score-computation step, leaving the normalization and aggregation steps unchanged.

Following SASRec, we compute STAttention for all positions in parallel. For a
user $u$ with a check-in sequence of length $L$, let
\begin{equation}
Q_u =
\begin{bmatrix}
q_{(u,t_1)}^\top\\
\vdots\\
q_{(u,t_L)}^\top
\end{bmatrix}
\in\mathbb{R}^{L\times d},\quad
K_u =
\begin{bmatrix}
k_1^\top\\
\vdots\\
k_L^\top
\end{bmatrix}
\in\mathbb{R}^{L\times d},\quad
V_u =
\begin{bmatrix}
v_1^\top\\
\vdots\\
v_L^\top
\end{bmatrix}
\in\mathbb{R}^{L\times d},
\end{equation}
where each row of $K_u$ and $V_u$ corresponds to a historical location. Let $\Delta T_u\in\mathbb{R}^{L\times L}$ and $\Delta S_u\in\mathbb{R}^{L\times L}$ be the time-gap and distance-gap matrices. To respect temporal causality, we define
\begin{equation}
[\Delta T_u]_{ij}=
\begin{cases}
t_i-t_j, & j\le i,\\
0, & j>i,
\end{cases}
\qquad
[\Delta S_u]_{ij}=
\begin{cases}
\|s_i - s_j\|_2, & j\le i,\\
0, & j>i,
\end{cases}
\end{equation}
where $s_i = (x_i, y_i)$ is the geographic coordinate of the $i$-th check-in. The score matrix of STAttention is then computed by applying $h(\cdot)$ and $g(\cdot)$ elementwise:
\begin{equation}
A'_u =
\left( \frac{Q_uK_u^\top}{\sqrt{d}} \right)
\odot h(\Delta T_u) \odot g(\Delta S_u),
\label{eq:stattention-matrix-score}
\end{equation}
where $\odot$ denotes the Hadamard product.

To prevent each position from attending to future check-ins, we introduce an additive causal mask $M_u\in\{0,-\infty\}^{L\times L}$:
\begin{equation}
[M_u]_{ij}=
\begin{cases}
0, & j\le i,\\
-\infty, & j>i.
\end{cases}
\end{equation}
The normalized attention matrix and the output are computed as
\begin{align}
\hat{A}'_u &= \mathrm{Softmax}(A'_u+M_u), \label{eq:stattention-matrix-softmax}\\
O_u &= \hat{A}'_u V_u, \label{eq:stattention-matrix-output}
\end{align}
where the softmax is applied row-wise. Each row of $O_u$ is the STAttention output for the query at the corresponding timestamp, and the mask ensures that this output depends only on the current and past check-ins. The matrix form is equivalent to the single-query formulation in Eqs.~\eqref{eq:stattention-score}--\eqref{eq:stattention-softmax}, but computes all positions in parallel for efficiency.

%% file: chapter/4experiment.tex
\section{Experiment}
\label{sec:experiment}

In this section, we evaluate whether incorporating spatio-temporal signals improves next-location recommendation on two LBSN datasets. We address three questions: (i) how STARec compares with RNN-, Flashback-, and attention-based baselines; (ii) when the spatio-temporal signal helps or hurts; and (iii) which components contribute to the observed gains.

\subsection{Datasets and Preprocessing}

Following Flashback~\cite{yang2020flashback}, we use two widely used check-in datasets from Foursquare\footnote{\url{https://sites.google.com/site/yangdingqi/home/foursquare-dataset}} and Gowalla\footnote{\url{https://snap.stanford.edu/data/loc-gowalla.html}}. Table~\ref{tab:dataset} summarizes their statistics. To avoid the cold-start problem~\cite{schnabel2022coldstart}, we remove users and locations with fewer than 60 interactions in Foursquare and fewer than 20 interactions in Gowalla. For each user \(u\), we split the historical sequence \(J^u\) following SASRec~\cite{kang2018sasrec}: the most recent action \(J^u_{|J^u|}\) is used for testing, the second most recent action \(J^u_{|J^u|-1}\) for validation, and all remaining actions for training. Thus, at test time, the input sequence contains both training and validation interactions.

\begin{table}[]
\centering
\caption{Statistics of the datasets}
\label{tab:dataset}
\begin{tabular}{l|ccclc}
\hline
Dataset    & \#users & \#locations & \#interactions & Collection period & \begin{tabular}[c]{@{}c@{}}avg. user \\ interactions\end{tabular} \\ \hline
Gowalla    & 26,336  & 49,618      & 2,085,579      & 02/2009-10/2010   & 79.2                                                              \\
Foursquare & 79,447  & 79,687      & 10,391,547     & 04/2012-09/2013   & 130.8                                                             \\ \hline
\end{tabular}
\end{table}

\subsection{Evaluation Protocol and Metrics}

We adopt two standard Top-\(k\) metrics, Hit Rate@\(k\) and NDCG@\(k\), to evaluate recommendation performance~\cite{he2017ncf}, with \(k=10\).

To avoid expensive computation over all user-location pairs, we follow the sampled evaluation setup of~\cite{he2017ncf, kang2018sasrec} and evaluate each user against 1,000 negative locations. Unlike random negative sampling, we sort candidate locations by distance to the last location in the input sequence and take the 1,000 closest ones. Since users tend to visit nearby locations next, this distance-aware protocol better reflects the spatial locality of POI visits and makes the evaluation more challenging, because nearby candidates are harder to distinguish. We denote the resulting metrics as $\text{HR}^+$@$k$ and $\text{NDCG}^+$@$k$.

\subsection{Comparison Methods}
\label{ch:comparison methods}

We compare STARec with three families of recommendation methods: RNN-based methods, Flashback variants, and attention-based methods. RNN-based methods treat historical interactions as user intentions to predict preferences. Flashback incorporates spatial and temporal modules after RNN layers. Attention-based methods use attention mechanisms to capture historical interaction information.

\begin{itemize}
    \item \textbf{RNN4Rec\textsuperscript{+}}: A variant of SASRec that replaces the attention layer with an RNN~\cite{elman1990rnn} to capture sequence information.
    \item \textbf{LSTM4Rec\textsuperscript{+}}: A variant of SASRec that replaces the attention layer with LSTM~\cite{graves2012lstm} to preserve long-term memory.
    \item \textbf{GRU4Rec\textsuperscript{+}}: A variant of SASRec that replaces the attention layer with GRU~\cite{cho2014gru}; it is more computationally efficient and is similar to~\cite{hidasi2018GRU4Rec}.
    \item \textbf{Flashback-RNN}~\cite{yang2020flashback}: An incremental method that uses spatial and temporal information to adjust RNN outputs. Its spatial and temporal expressions are similar to standard attention.
    \item \textbf{Flashback-LSTM}: A Flashback variant in which the RNN layers are replaced by LSTM layers to capture long-term information.
    \item \textbf{Flashback-GRU}: A Flashback variant in which the RNN layers are replaced by GRU layers for computational efficiency.
    \item \textbf{SASRec}~\cite{kang2018sasrec}: An attention-based method that models user action sequences and is inspired by~\cite{vaswani2017attn}. Its parallel sequence formulation makes it more computationally efficient than RNN-based methods.
\end{itemize}

For fair comparison, we implement RNN4Rec\textsuperscript{+}, Flashback, and SASRec in PyTorch with the Adam optimizer~\cite{kingma2014adam}. For all methods, we set the latent dimension \(d=32\), search the learning rate over \(\{0.01, 0.005, 0.001\}\), and set the number of neural network layers \(l=2\). The maximum sequence length \(n\) is set to 200 for both Foursquare and Gowalla. For STARec, we set \(\lambda_t=0.1\) and \(\lambda_s=1000\), following Flashback, to keep the main comparison controlled. We analyze the effect of these coefficients below.

\subsection{Results}

\begin{table}[h]
\centering
\caption{Recommendation performance. The best performing method in each row is boldfaced, and the second best method in each row is underlined.}
\label{tab:result}
\resizebox{\textwidth}{!}{%
\begin{tabular}{clcccccccc}
\hline
Dataset                     & Metric  & RNN4Rec$^+$ & LSTM4Rec$^+$ &  GRU4Rec$^+$ & Flashback-RNN & Flashback-LSTM & Flashback-GRU & SASRec & STARec \\ \hline
\multirow{2}{*}{Gowalla}    & HR$^+$\text{@}10   & 0.3169  & 0.3661  & 0.3597   & 0.4176        & 0.4210        & 0.4239         & \underline{0.4340} & \textbf{0.4482} \\
                            & NDCG$^+$\text{@}10 & 0.2084  & 0.2421  & 0.2382   & 0.2702        & 0.2714        & 0.2715         & \underline{0.3076} & \textbf{0.3108} \\ \hline
\multirow{2}{*}{Foursquare} & HR$^+$\text{@}10   & 0.2372  & 0.3514  & 0.3572   & 0.3368        & 0.3453       & 0.3482         & \textbf{0.4109} & \underline{0.4048} \\
                            & NDCG$^+$\text{@}10 & 0.1385  & 0.2106  & 0.2155   & 0.1942        & 0.1999        & 0.2000         & \textbf{0.2689} & \underline{0.2547} \\ \hline
\end{tabular}%
}
\end{table}

Table~\ref{tab:result} presents the recommendation performance of all methods on the two datasets. Attention-based models occupy the top two positions on both datasets. On Gowalla, STARec achieves the best HR\(^+\)@10 (0.4482) and NDCG\(^+\)@10 (0.3108), outperforming SASRec by about 3.3\% and 1.0\% relative, respectively. On Foursquare, SASRec is the strongest method (HR\(^+\)@10 = 0.4109, NDCG\(^+\)@10 = 0.2689), while STARec is second (0.4048 and 0.2547), corresponding to relative decreases of about 1.5\% and 5.3\%. Among RNN-based and Flashback variants, Flashback-RNN improves over RNN4Rec\textsuperscript{+} on both datasets. Flashback-LSTM and Flashback-GRU improve over their corresponding X4Rec counterparts on Gowalla, but underperform them on Foursquare. These results suggest that the spatio-temporal signal is beneficial on Gowalla but not consistently beneficial on Foursquare. We analyze this phenomenon in the following subsections.

\subsection{Analysis}

We analyze the training process, parameter sensitivity, and ablation to explain the observed behavior.

\subsubsection{Training Process Analysis}

\begin{figure}[h]
    \centering
    \includegraphics[width=1.0\linewidth]{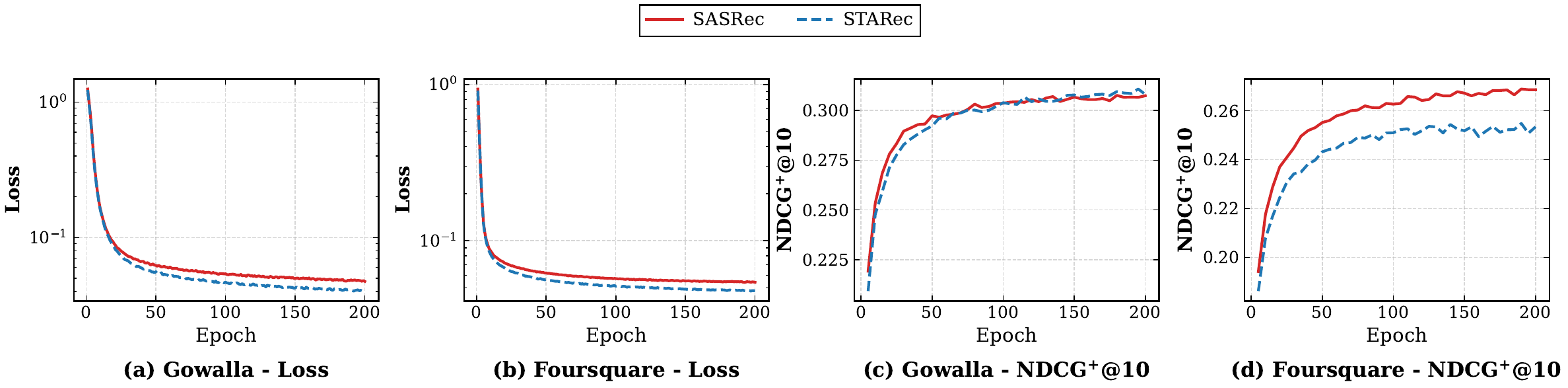}
    \caption{Training process and performance (NDCG\textsuperscript{+}@10) between SASRec and STARec on Gowalla and Foursquare.}
    \label{fig:training process}
\end{figure}

Figure~\ref{fig:training process} shows the training loss and NDCG\(^+\)@10 of SASRec and STARec. In the loss panels (a) and (b), STARec attains lower training loss than SASRec on both datasets, which suggests that incorporating the spatio-temporal signal improves optimization. However, its test NDCG\(^+\)@10 is not consistently better than SASRec, especially on Foursquare, which suggests overfitting rather than a general improvement. One possible explanation is that Gowalla is sparser (average user interactions = 79.2) than Foursquare (average user interactions = 130.8), so the hand-crafted spatio-temporal signal may overlap with information already present in the observed sequence. This overlap can lower training loss while hurting test performance.

\subsubsection{Parameter Study}

\begin{figure}[h]
    \centering
    \includegraphics[width=1.0\linewidth]{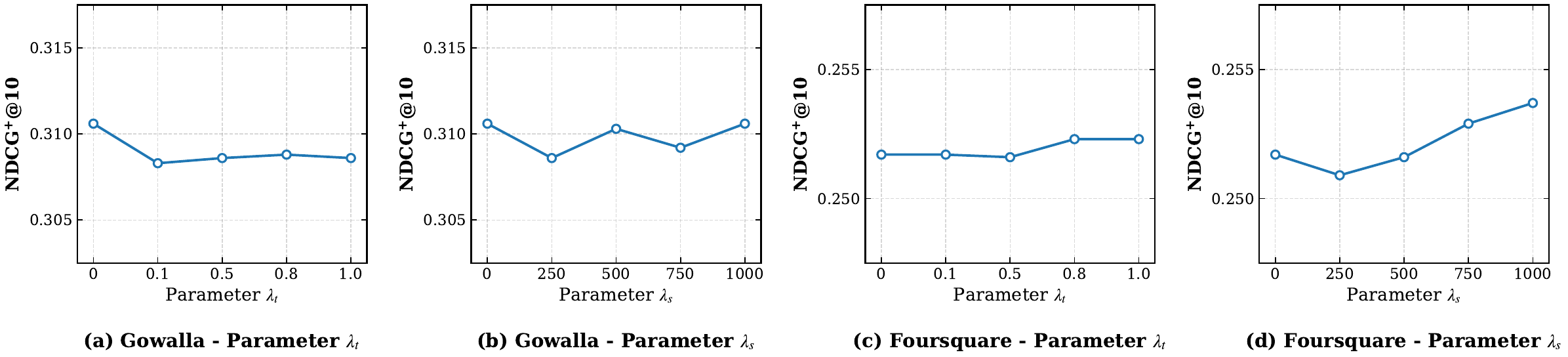}
    \caption{Effect of the coefficient \(\lambda_t\) and \(\lambda_s\) on ranking performance (NDCG\textsuperscript{+}@10).}
    \label{fig:parameter study}
\end{figure}

Figure~\ref{fig:parameter study} shows the effect of the temporal coefficient \(\lambda_t\) and spatial coefficient \(\lambda_s\) on NDCG\(^+\)@10. We conduct a one-factor-at-a-time analysis to isolate each signal: when varying \(\lambda_t\) over \(\{0,0.1,0.5,0.8,1.0\}\), we set \(\lambda_s=0\); when varying \(\lambda_s\) over \(\{0,250,500,750,1000\}\), we set \(\lambda_t=0\). Thus, the zero point on each curve corresponds to disabling the varying term while the other term is also zero, i.e., the shared baseline with both signals disabled.

The effect of each signal is dataset-dependent. On Gowalla, enabling only the temporal term (Fig.~\ref{fig:parameter study}(a)) reduces NDCG\(^+\)@10 from about 0.3108 at \(\lambda_t=0\) to about 0.308 at non-zero values, whereas enabling only the spatial term (Fig.~\ref{fig:parameter study}(b)) fluctuates between about 0.308 and 0.3106. On Foursquare, varying \(\lambda_t\) alone (Fig.~\ref{fig:parameter study}(c)) has little effect, while increasing \(\lambda_s\) alone (Fig.~\ref{fig:parameter study}(d)) raises NDCG\(^+\)@10 from about 0.2520 to about 0.2537. These results suggest that the spatial signal is the main source of gain on Foursquare, whereas the temporal signal alone is not beneficial on Gowalla. Note that this is an isolated single-factor analysis rather than a joint grid search; in the main comparison, we fix \(\lambda_t=0.1\) and \(\lambda_s=1000\) following Flashback to ensure a controlled comparison.

\subsubsection{Ablation Study}

\begin{table}[h]
\centering
\caption{Ablation analysis (NDCG\textsuperscript{+}@10) on two datasets.}
\label{tab:ablation}
\begin{tabular}{lcc}
\hline
Architecture    & Gowalla & Foursquare \\ \hline
Default         & \textbf{0.3108}  &\textbf{ 0.2547}     \\
w/o time factor       & 0.3106  & 0.2537     \\
w/o distance factor   & 0.3083  & 0.2517     \\ \hline
\end{tabular}
\end{table}

Table~\ref{tab:ablation} reports the ablation results on NDCG\(^+\)@10. The default setting uses \(\lambda_t=0.1\) and \(\lambda_s=1000\), consistent with Table~\ref{tab:result}. On Foursquare, removing either factor hurts performance, and removing the distance factor causes a larger drop than removing the time factor. On Gowalla, removing the time factor only slightly changes performance (0.3106 vs. 0.3108), whereas removing the distance factor causes a larger drop (0.3083), which is consistent with the parameter study in Fig.~\ref{fig:parameter study}: the spatial term is the main contributor on Gowalla, while the temporal term has little positive effect when isolated.

Analyses suggest that incorporating the spatio-temporal signal can lead to overfitting. Similar phenomena have been reported in~\cite{ArchitecturalLimitationsIntensityAware2026}, where different signals are incorporated to improve recommendation performance. One possible explanation is that user-location interactions contain more complicated spatial and temporal information than the explicit functions in Eqs.~\eqref{eq:spatial-term} and~\eqref{eq:temporal-term}. As a result, the hand-crafted signal may overlap with the observed spatio-temporal information, leading to overfitting and degraded recommendation performance.

%% file: chapter/5conclusion.tex
\section{Conclusion}
\label{sec:conclusion}


We proposed STARec, which injects Flashback-style spatio-temporal modulation into SASRec via SpatioTemporal Attention (STAttention) while preserving softmax normalization and causal parallel computation. Experiments on Gowalla and Foursquare show conditional benefits: STARec is best on Gowalla, whereas SASRec remains stronger on Foursquare. A distance-aware protocol that selects the 1,000 closest locations makes evaluation more spatially realistic and challenging. Analysis suggests that lower training loss does not guarantee better test performance; the temporal term can be redundant or harmful on sparse data, while the spatial term is the main contributor. Spatio-temporal signals should thus be injected selectively. Future work includes learnable modulation, density-aware regularization, and broader datasets.

%% file: references.bib
@inproceedings{kang2018sasrec,
  title={Self-attentive sequential recommendation},
  author={Kang, Wang-Cheng and McAuley, Julian},
  booktitle={2018 IEEE international conference on data mining (ICDM)},
  pages={197--206},
  year={2018},
  organization={IEEE}
}

@inproceedings{yang2020flashback,
  title={Location prediction over sparse user mobility traces using rnns},
  author={Yang, Dingqi and Fankhauser, Benjamin and Rosso, Paolo and Cudre-Mauroux, Philippe},
  booktitle={Proceedings of the twenty-ninth international joint conference on artificial intelligence},
  pages={2184--2190},
  year={2020}
}

@article{ArchitecturalLimitationsIntensityAware2026,
  title = {Architectural {{Limitations}} in {{Intensity-Aware Sequential Recommendation}}: A {{Negative Result}} and {{Mechanism Analysis}}},
  author = {A, Shyraliiev and I, Pyshnograiev},
  year = 2026,
  month = jun,
  journal = {Artificial Intelligence},
  volume = {31},
  number = {AI.2026.31(2)},
  pages = {143--155},
  doi = {10.15407/jai2026.02.143},
  langid = {english},
}

@inproceedings{hidasi2018GRU4Rec,
  title={Recurrent neural networks with top-k gains for session-based recommendations},
  author={Hidasi, Bal{\'a}zs and Karatzoglou, Alexandros},
  booktitle={Proceedings of the 27th ACM international conference on information and knowledge management},
  pages={843--852},
  year={2018}
}

@inproceedings{he2017ncf,
  title={Neural collaborative filtering},
  author={He, Xiangnan and Liao, Lizi and Zhang, Hanwang and Nie, Liqiang and Hu, Xia and Chua, Tat-Seng},
  booktitle={Proceedings of the 26th international conference on world wide web},
  pages={173--182},
  year={2017}
}

@article{elman1990rnn,
  title={Finding structure in time},
  author={Elman, Jeffrey L},
  journal={Cognitive science},
  volume={14},
  number={2},
  pages={179--211},
  year={1990},
  publisher={Wiley Online Library}
}

@article{graves2012lstm,
  title={Long short-term memory},
  author={Graves, Alex},
  journal={Supervised sequence labelling with recurrent neural networks},
  pages={37--45},
  year={2012},
  publisher={Springer}
}

@inproceedings{cho2014gru,
  title={Learning phrase representations using RNN encoder--decoder for statistical machine translation},
  author={Cho, Kyunghyun and Van Merri{\"e}nboer, Bart and Gul{\c{c}}ehre, {\c{C}}a{\u{g}}lar and Bahdanau, Dzmitry and Bougares, Fethi and Schwenk, Holger and Bengio, Yoshua},
  booktitle={Proceedings of the 2014 conference on empirical methods in natural language processing (EMNLP)},
  pages={1724--1734},
  year={2014}
}

@article{vaswani2017attn,
  title={Attention is all you need},
  author={Vaswani, Ashish},
  journal={arXiv preprint arXiv:1706.03762},
  year={2017}
}

@article{kingma2014adam,
  title={Adam: A method for stochastic optimization},
  author={Kingma, Diederik P and Ba, Jimmy},
  journal={arXiv preprint arXiv:1412.6980},
  year={2014}
}

@article{schnabel2022coldstart,
  title={Where do we go from here? guidelines for offline recommender evaluation},
  author={Schnabel, Tobias},
  journal={arXiv preprint arXiv:2211.01261},
  year={2022}
}

@inproceedings{rendle2010factorizing,
  title={Factorizing personalized markov chains for next-basket recommendation},
  author={Rendle, Steffen and Freudenthaler, Christoph and Schmidt-Thieme, Lars},
  booktitle={Proceedings of the 19th international conference on World wide web},
  pages={811--820},
  year={2010}
}

@inproceedings{figueiredo2016tribeflow,
  title={Tribeflow: Mining \& predicting user trajectories},
  author={Figueiredo, Flavio and Ribeiro, Bruno and Almeida, Jussara M and Faloutsos, Christos},
  booktitle={Proceedings of the 25th international conference on world wide web},
  pages={695--706},
  year={2016}
}

@article{hidasi2015session,
  title={Session-based recommendations with recurrent neural networks},
  author={Hidasi, Bal{\'a}zs and Karatzoglou, Alexandros and Baltrunas, Linas and Tikk, Domonkos},
  journal={arXiv preprint arXiv:1511.06939},
  year={2015}
}

@inproceedings{tan2016improved,
  title={Improved recurrent neural networks for session-based recommendations},
  author={Tan, Yong Kiam and Xu, Xinxing and Liu, Yong},
  booktitle={Proceedings of the 1st workshop on deep learning for recommender systems},
  pages={17--22},
  year={2016}
}

@inproceedings{li2017neural,
  title={Neural attentive session-based recommendation},
  author={Li, Jing and Ren, Pengjie and Chen, Zhumin and Ren, Zhaochun and Lian, Tao and Ma, Jun},
  booktitle={Proceedings of the 2017 ACM on Conference on Information and Knowledge Management},
  pages={1419--1428},
  year={2017}
}

@inproceedings{sun2019bert4rec,
  title={BERT4Rec: Sequential recommendation with bidirectional encoder representations from transformer},
  author={Sun, Fei and Liu, Jun and Wu, Jian and Pei, Changhua and Lin, Xiao and Ou, Wenwu and Jiang, Peng},
  booktitle={Proceedings of the 28th ACM international conference on information and knowledge management},
  pages={1441--1450},
  year={2019}
}

@inproceedings{ye2011exploiting,
  title={Exploiting geographical influence for collaborative point-of-interest recommendation},
  author={Ye, Mao and Yin, Peifeng and Lee, Wang-Chien and Lee, Dik-Lun},
  booktitle={Proceedings of the 34th international ACM SIGIR conference on Research and development in Information Retrieval},
  pages={325--334},
  year={2011}
}

@inproceedings{li2020time,
  title={Time interval aware self-attention for sequential recommendation},
  author={Li, Jiacheng and Wang, Yujie and McAuley, Julian},
  booktitle={Proceedings of the 13th international conference on web search and data mining},
  pages={322--330},
  year={2020}
}

@inproceedings{feng2018deepmove,
  title={Deepmove: Predicting human mobility with attentional recurrent networks},
  author={Feng, Jie and Li, Yong and Zhang, Chao and Sun, Funing and Meng, Fanchao and Guo, Ang and Jin, Depeng},
  booktitle={Proceedings of the 2018 world wide web conference},
  pages={1459--1468},
  year={2018}
}

@inproceedings{liu2016predicting,
  title={Predicting the next location: A recurrent model with spatial and temporal contexts},
  author={Liu, Qiang and Wu, Shu and Wang, Liang and Tan, Tieniu},
  booktitle={Proceedings of the AAAI conference on artificial intelligence},
  volume={30},
  number={1},
  year={2016}
}

@inproceedings{lian2020geography,
  title={Geography-aware sequential location recommendation},
  author={Lian, Defu and Wu, Yongji and Ge, Yong and Xie, Xing and Chen, Enhong},
  booktitle={Proceedings of the 26th ACM SIGKDD international conference on knowledge discovery \& data mining},
  pages={2009--2019},
  year={2020}
}

@inproceedings{luo2021stan,
  title={Stan: Spatio-temporal attention network for next location recommendation},
  author={Luo, Yingtao and Liu, Qiang and Liu, Zhaocheng},
  booktitle={Proceedings of the web conference 2021},
  pages={2177--2185},
  year={2021}
}

@inproceedings{noulas2012mining,
  title={Mining user mobility features for next place prediction in location-based services},
  author={Noulas, Anastasios and Scellato, Salvatore and Lathia, Neal and Mascolo, Cecilia},
  booktitle={2012 IEEE 12th international conference on data mining},
  pages={1038--1043},
  year={2012},
  organization={IEEE}
}

@article{zhao2020go,
  title={Where to go next: A spatio-temporal gated network for next poi recommendation},
  author={Zhao, Pengpeng and Luo, Anjing and Liu, Yanchi and Xu, Jiajie and Li, Zhixu and Zhuang, Fuzhen and Sheng, Victor S and Zhou, Xiaofang},
  journal={IEEE Transactions on Knowledge and Data Engineering},
  volume={34},
  number={5},
  pages={2512--2524},
  year={2020},
  publisher={IEEE}
}

@article{yang2014modeling,
  title={Modeling user activity preference by leveraging user spatial temporal characteristics in LBSNs},
  author={Yang, Dingqi and Zhang, Daqing and Zheng, Vincent W and Yu, Zhiyong},
  journal={IEEE Transactions on Systems, Man, and Cybernetics: Systems},
  volume={45},
  number={1},
  pages={129--142},
  year={2014},
  publisher={IEEE}
}

@inproceedings{kong2018hst,
  title={HST-LSTM: A hierarchical spatial-temporal long-short term memory network for location prediction.},
  author={Kong, Dejiang and Wu, Fei},
  booktitle={Ijcai},
  volume={18},
  number={7},
  pages={2341--2347},
  year={2018}
}

@article{gonzalez2008understanding,
  title={Understanding individual human mobility patterns},
  author={Gonzalez, Marta C and Hidalgo, Cesar A and Barabasi, Albert-Laszlo},
  journal={nature},
  volume={453},
  number={7196},
  pages={779--782},
  year={2008},
  publisher={Nature Publishing Group UK, London}
}
